# Waveguide-integrated NbTiN single-photon detector with a 1.78 ns reset time at 532 nm

Amir Targholizadeh,[1,†] Saraswati Behera,[1,2,†] Aswini K. Pattanayak,[1,2] Kristina Malinowski,[3] Jagi Rout,[1] Holland K. Frieling,[3] Benjamin E. C. Koltenbah,[4] Harry A. Atwater,[3] and Pankaj K. Jha[1,2,a)]

*[1]Quantum Technology Laboratory ⟨Q|T|L⟩, Department of Electrical Engineering and Computer Science, Syracuse University, Syracuse, New York 13244, USA*

*[2]Institute for Quantum & Information Sciences, Syracuse University, Syracuse, New York 13244, USA*

*[3]Thomas J. Watson Laboratory of Applied Physics, California Institute of Technology, Pasadena, California 91125, USA*

*[4]Boeing Engineering & Technology Innovation, P.O. Box 3707 MC 1M-201, Seattle, Washington 98124, USA*

*[a)]Author to whom correspondence should be addressed: pkjha@syr.edu*

[†]A. T. and S. B. contributed equally to this work.

## Abstract

Waveguide-integrated superconducting nanowire single-photon detectors (SNSPDs) offer an on-chip route to high-speed, low-noise photon detection, but they have been developed mostly for telecom wavelengths, whereas satellite laser ranging and many quantum emitters use visible light. Here, we report the 532 nm characterization of an SNSPD in which a 20 μm long U-shaped niobium-titanium nitride (NbTiN) nanowire absorbs the light guided in a silicon nitride waveguide. At 3.6 K the photon count rate reaches a plateau at 0.67 times the switching current, indicating saturated internal detection efficiency, and the dark count rate is at most 1 count/s up to 0.81 times the switching current. The low inductance of the short nanowire gives a reset time of 1.78 ns, about one-fifth of that reported for a waveguide-integrated NbTiN detector with a nanowire about 300 μm long. The system detection efficiency is $2.4 \times 10^{-4}$, limited mainly by the free-space coupling into the grating. The system timing jitter, 82.1 ps full width at half maximum, is an upper bound dominated by the 72 ps laser pulse; assuming Gaussian profiles, removing the pulse width in quadrature leaves about 40 ps. The short reset time and low dark count rate are relevant for the time-resolved detection of visible photons guided or generated on a photonic chip.

Waveguide-integrated superconducting nanowire single-photon detectors (SNSPDs) are compact, efficient detectors for on-chip photonic technologies in quantum computation,[1] sensing,[2,3] quantum information[4] and communication.[5,6] Because the guided mode is confined to the waveguide and absorbed as it propagates along the nanowire, a short wire can reach a high detection efficiency,[7–10] and the detectors can be integrated with quantum photonic circuits. Free-space SNSPDs, by contrast, need optical structures such as cavities or metasurfaces to absorb normally incident light efficiently in a thin nanowire.[11] They complement on-chip sources, for example of high-dimensional entangled states,[12] can be made polarization sensitive,[13,14] and are used for on-chip photon manipulation and nanoscale optical metrology.[15–17] Most waveguide-integrated SNSPDs have been developed for telecom wavelengths.[18] Many quantum emitters, however, produce visible single photons, among them color centers in hexagonal boron nitride (*h*BN).[19–21] Satellite laser ranging, which has been demonstrated with SNSPDs, also uses visible light at 532 nm.[22] These applications, like time-resolved photoluminescence spectroscopy of on-chip emitters,[16] need detectors with very low noise and high temporal resolution. The reset time sets the dead time and thus the maximum count rate,[23] and the timing jitter sets the temporal resolution.[24–28] SNSPDs with a short reset time and saturated efficiency have recently been demonstrated at 1550 nm with epitaxial niobium nitride nanowires.[29] Waveguide-integrated detectors with reset times below 1 ns have been reported at telecom wavelengths,[30–32] and waveguide-integrated SNSPDs have been operated at visible wavelengths on silicon nitride (SiN)[7,33] and diamond.[34,35] The waveguide-integrated niobium-titanium nitride (NbTiN) detector of Ref. 7, characterized from 532 to 1640 nm, has a U-shaped nanowire that runs along 150 μm of waveguide (about 300 μm of wire). Its reset time of 9.8 ns, measured with 1550 nm photons, is more than ten times the sub-nanosecond reset times reported at telecom wavelengths. This is consistent with a reset time set by the kinetic inductance of the long nanowire and not by the wavelength.[23]

In this work, we characterize an SNSPD integrated with an SiN waveguide, fabricated by Quantum Opus (supplementary Sec. I) and intended for light that is already guided or generated on the chip. A U-shaped NbTiN nanowire (7 nm thick, 100 nm wide and 20 μm long in total) lies on the waveguide and absorbs the evanescent field of the guided mode; a photon absorbed in the nanowire creates a resistive hotspot that produces a voltage pulse. NbTiN on SiN is an established platform for waveguide-integrated detectors,[7,33] and NbTiN SNSPDs have reached timing jitter below 10 ps[25] and saturated internal detection efficiency.[36] Because the guided mode is absorbed strongly at visible wavelengths,[33] the nanowire can be short: mode-solver simulations show that its two 10 μm long arms attenuate the fundamental transverse-electric (TE) mode at 532 nm by about 34 dB (supplementary Sec. II and Fig. S1). Because the nanowire is short, its kinetic inductance is low, and the device resets in 1.78 ns, close to the 1.7 ns of an NbTiN waveguide detector at telecom wavelengths.[37] It was designed for 585 nm, within the $(580 \pm 10)$ nm band that contains the zero-phonon lines of more than 85% of the quantum emitters engineered in few-layer hBN.[19] It was characterized at 532 nm, the wavelength of our picosecond laser.

Figure 1(a) shows the device. The grating (period 388 nm) was designed to couple 585 nm light incident at 3.7° into the waveguide mode; according to finite-difference time-domain simulations, it also meets the phase-matching condition for 532 nm light incident at about 13.5° (supplementary Sec. III and Fig. S2). The SiN waveguide is 120 nm thick and 400 nm wide and is designed to be single-mode for each polarization at 585 nm. The core has n = 2.03 at 532 nm;[38] it lies on $SiO_2$ ($n = 1.471$) and is covered by about 10 nm of $Al_2O_3$ and 100 nm of $SiO_2$. The device was characterized from 3.6 to 13.0 K in a closed-cycle cryostat with optical access (attocube attoDRY800). For the optical measurements, light was launched into the waveguide through the grating coupler and taper. A cryogenic microscope objective (0.82 NA) focused the laser onto the grating coupler and imaged the device under illumination by a green light-emitting diode. A half-wave plate matched the laser polarization to the grating coupler. A source-measure unit biased the nanowire through a 10 kΩ series resistor and the DC port of a bias tee, whose RF port led to the room-temperature amplifiers. The amplified output pulses were counted with a time tagger (Swabian Time Tagger Ultra).

Figure 1(b) shows the current–voltage characteristics at 3.6 and 4.5 K, the two operating temperatures of this work. The switching currents are $I_c$ = 13.8 and 11.4 µA, and the retrapping currents are $I_r$ = 2.2 and 1.8 µA, respectively (3.6 to 7.5 K in supplementary Fig. S3). Figure 1(c) shows the low-bias resistance $R$, measured with a 1 µA probe current, from 3.6 to 13.0 K. A fit of the logistic function $R(T) = R_n/\{1 + \exp[-(T - T_c^r)/w]\}$ gives the normal-state resistance $R_n = (363 \pm 3)$ kΩ and the midpoint $T_c^r = (8.8 \pm 0.1)$ K. Because the retrapping current falls below the 1 µA probe current above 8.1 K, $T_c^r$ is a lower bound. Figure 1(d) shows the switching current versus temperature (no switching resolved at and above 8.4 K). From 3.6 to 7.0 K we fitted $I_c = I_0[1 - (T/T_c^{sw})^2]^{3/2}$, a common empirical form for the depairing current that is not expected to hold close to the transition.[39] The fit gives $I_0 = (19.1 \pm 0.2)$ µA and $T_c^{sw} = (8.2 \pm 0.1)$ K. $T_c^{sw}$ lies below $T_c^r$, the midpoint of the broad transition, because the switching current vanishes near its onset.

Figure 2 shows the photon count rate (PCR) and dark count rate (DCR) at 3.6 K against the bias current $I_b$ (readout circuit in supplementary Fig. S4). $I_b$ is normalized to the switching current $I_c$ = 13.9 µA measured immediately before the sweep. This value agrees with the 13.8 µA of Fig. 1 within the 0.2 µA step of the bias sweep. Under 532 nm illumination of 0.78 nW, or $2.09 \times 10^9$ photons/s measured before the cryostat window, the PCR rises with bias and reaches a plateau of $5.0 \times 10^5$ counts/s. The system detection efficiency, the plateau count rate divided by this photon flux, is $2.4 \times 10^{-4}$. It is limited mainly by the coupling of the focused beam into the grating coupler, which was designed for 585 nm: at 532 nm the coupler accepts light only near 13.5°, a small part of the angular spread of the 0.82 NA objective. Transmission and scattering losses at the cryostat interface may also contribute. This free-space coupling serves here only to launch light into the waveguide and is not needed when the light is guided or generated on the chip, where the relevant figure is the on-chip detection efficiency. The simulated absorption of more than 99.9% of the fundamental TE mode and the saturated internal detection efficiency indicate that the on-chip detection efficiency is high; separating it from the coupling loss would require reference structures that this device does not have.

We measured the DCR without illumination for 1 s per point, which gives a resolution of 1 count/s. The DCR is at most 1 count/s from the plateau onset (9.3 µA) up to 11.2 µA ($0.81I_c$) and then rises steeply to $1.2 \times 10^4$ counts/s at $0.93I_c$. Above about $0.93I_c$ the dark counts raise the measured PCR, whereas the dark-corrected PCR (PCR − DCR) stays on the plateau up to $0.97I_c$. A fit of PCR −

DCR with the error-function sigmoid of the Fano-fluctuation model[40,41] places the onset of the plateau, where the fit reaches 98% of its maximum, at 9.31 µA ($0.67I_c$). The optimal bias range is therefore 9.3 to 11.2 µA ($0.67I_c$ to $0.81I_c$; shaded in Fig. 2), where the PCR is on the plateau and the DCR is at most 1 count/s. At 4.5 K (supplementary Fig. S5; $I_c$ = 11.25 µA, measured before the sweep) the plateau starts at $0.81I_c$, where the DCR is already about 30 counts/s, so all further measurements were made at 3.6 K.

Two cascaded room-temperature low-noise amplifiers (0.1 to 1000 MHz; about 46 dB nominal gain including the bias tee) amplified the output pulses. An oscilloscope (Rohde & Schwarz RTE1204 with 2 GHz bandwidth and 5 GSa/s, interpolated to 50 ps sample spacing) recorded them at a constant bias of 11.0 µA under pulsed 532 nm illumination. The acquisition software kept isolated pulses with single-pulse exponential fits of $R^2 \geq 0.9$; after alignment at the 50% rising edge, baseline subtraction and removal of eight outliers (supplementary Sec. VII), 999 pulses remained (Fig. 3). As is usual for waveguide-integrated SNSPDs,[8,30,37,42] we fitted a single exponential $A \exp[-(t - t_{\mathrm{pk}})/\tau]$ to the falling edge of the mean pulse, from the peak (amplitude $A$, time $t_{\mathrm{pk}}$) to the first sample below 5% of the peak. Its $1/e$ decay time, the reset time, is $\tau$ = 1.78 ns with a statistical error of 0.005 ns. The main uncertainty comes from the fit window: starting the fit up to 1 ns after the peak, or ending it 3.5 ns after the peak, gives 1.74 to 1.90 ns. The same fit to the single pulses gives a median of 1.80 ns and a standard deviation of 0.14 ns. To test this spread, we built synthetic pulses by adding each recorded pulse’s readout noise (8.5 to 14.5 ns after the edge) to the mean pulse and fitted them in the same way. They show the same 0.14 ns spread, so the spread reflects noise rather than a real variation of the reset time. The $R^2$ selection changes the mean $\tau$ of the synthetic pulses by less than 0.01 ns and therefore does not bias the result. The mean-pulse $\tau$ stays between 1.77 and 1.80 ns from 8.0 to 13.0 µA [supplementary Fig. S6(c); single-pulse distributions in Fig. S7].

If the reset is limited by kinetic inductance, $\tau = L/R_{\mathrm{L}}$,[23] so with the load resistance $R_{\mathrm{L}} = 50\ \Omega$ the measured $\tau$ corresponds to a total series inductance of 89 nH. From the normal-state resistance, the expected kinetic inductance is $L_{\mathrm{k}} \approx \hbar R_{\mathrm{n}}/(\pi\Delta)$ = 57 nH for $R_{\mathrm{n}}$ = 363 kΩ and $\Delta = 1.76k_{\mathrm{B}}T_{\mathrm{c}}^{\mathrm{r}}$.[43] Because $T_{\mathrm{c}}^{\mathrm{r}}$ is a lower bound, this is an upper bound, at most about two-thirds of the measured total; the remainder may come from the leads and the readout. The bias independence of $\tau$ supports a reset limited by kinetic inductance. The total inductance is low because the nanowire has only about 200 squares (20 µm/100 nm). Its inductance per square is nonetheless high for NbTiN, as expected from its sheet resistance of about 1.8 kΩ per square ($R_{\mathrm{n}}/200$). Supplementary Table S1 compares the device with other waveguide-integrated detectors. The reset time is comparable to the 1.7 ns of a 45 µm long NbTiN waveguide detector at 1550 nm.[37] It is longer than the 0.87 ns of a 20 µm long NbTiN nanowire on a $Ta_2O_5$ waveguide,[32] which may reflect a lower sheet resistance of that film. Two contributions explain why our reset time is only about one-fifth of that of Ref. 7, although its nanowire, also 100 nm wide, is about 15 times longer: the series inductance of the leads and readout does not scale with the nanowire length, and the inductance per square may differ between the films.

We measured the timing jitter with the setup of supplementary Fig. S8. Pulses from a 532 nm picosecond diode laser (PicoQuant LDH-D-FA-530L) at 10 MHz were split between a fast silicon photodiode (Thorlabs DET025AFC), which provides the timing reference, and the SNSPD. The time tagger, in its high-resolution mode, recorded the delay from each reference pulse to the next SNSPD detection in 3 ps bins. The laser pulse, 72 ps full width at half maximum (FWHM), is the largest contribution to the measured jitter. At $I_b = 11.0$ µA, the highest measured bias inside the optimal range, the delay histogram (1.53 million detections) has an FWHM of $(82.1 \pm 0.2)$ ps [Fig. 4(a)]. This system value includes the laser pulse, the photodiode (at most about 14 ps FWHM[44]), the time tagger (a few picoseconds rms per channel in its high-resolution mode[45]) and the electrical noise of the room-temperature readout. Since nothing is subtracted, it is an upper bound on the detector jitter. Figure 4(b) shows the FWHM from 8.0 to 11.5 µA. It decreases from 121.4 to 75.7 ps as the bias increases. The pulse height grows from about 107 to 170 mV [supplementary Fig. S9(a)], which steepens the rising edge at the fixed 90 mV trigger level and reduces both the noise-induced jitter and the time walk. In addition, the intrinsic jitter of SNSPDs decreases with bias.[28] Within the optimal bias range the FWHM is 82.1 to 105.8 ps.

The detection probability per laser pulse was 1.0% at 11.0 µA and at most 1.07% over the bias range of Fig. 4(b). Because the fast photodiode needs a strong signal, the light in the SNSPD arm must be attenuated strongly. Otherwise, several photons per pulse reach the SNSPD, which then fires on the first photon near the leading edge of the pulse and gives a histogram narrower than the pulse. To confirm that we measured the jitter for a single incident photon, we varied the detection probability per pulse at 11.0 µA from 0.27% to 73.675% by rotating a polarizer in front of a fixed analyzer in the SNSPD arm. The FWHM stays at $(82.2 \pm 0.6)$ ps (mean ± standard deviation of 24 points; supplementary Fig. S10). Even at $p = 73.675\%$, which for Poisson light corresponds to a mean of $-\ln(1 - p) = 1.33$ photons per pulse that could each trigger a detection, first-photon timing does not narrow the histogram. Because the FWHM does not depend on the detection probability, the measurement is in the single-photon regime, and, assuming Gaussian profiles, the laser pulse can be removed in quadrature as $\sqrt{(\mathrm{FWHM}^2 - 72^2)}$. Applied to the 24-point series, this gives $(39.7 \pm 1.3)$ ps, with the 72 ps pulse width taken from the manufacturer’s calibration data. The result changes by about 1.8 ps for each 1 ps change of the pulse width, for which no uncertainty is quoted. It still contains the photodiode and time-tagger contributions.

In summary, we have used 532 nm light to characterize an NbTiN SNSPD integrated with an SiN waveguide. The detector operates at 3.6 K, well below its resistive superconducting transition at 8.8 K. The photon count rate reaches a plateau at $0.67I_c$, indicating saturated internal detection efficiency, and the dark count rate is at most 1 count/s up to $0.81I_c$. The 20 µm long nanowire gives a reset time of 1.78 ns, about one-fifth of the 9.8 ns of a waveguide-integrated NbTiN detector with a nanowire about 300 µm long. The system timing jitter, 82.1 ps FWHM at 11.0 µA, is an upper bound dominated by the 72 ps laser pulse. We expect similar timing at the 585 nm hBN emission:[46,47] the reset time does not depend on the photon energy, and the intrinsic jitter increases only weakly as the photon energy decreases,[28,48] which at 585 nm is only 9% lower. Resolving the intrinsic detector jitter requires a shorter laser pulse, a lower-jitter reference and cryogenic amplification. A lower operating temperature would also raise the switching current and the signal-to-noise ratio of the pulses. The device is a building block for the time-resolved detection of visible photons guided or generated on a photonic chip, for example from integrated quantum emitters,[49] provided that the on-chip efficiency is confirmed with reference structures.

## Supplementary Material

See the supplementary material for the fabrication, the simulations (Figs. S1 and S2), the readout circuit and current–voltage, count-rate and reset-time data (Figs. S3–S7), a comparison with other detectors (Table S1) and the timing-jitter measurements (Figs. S8–S10).

## Acknowledgments

This work was supported by the DARPA Photon-Efficient Nanoscale Optical Metrology (PhENOM) program (DARPA-PA-23-03-09). We thank Quantum Opus for providing the scanning electron micrographs. We thank Dr. Döndü Sahin (Boeing Research & Technology) for helpful discussions.

## Author Declarations

### *Conflict of Interest*

The authors have no conflicts to disclose.

### *Author Contributions*

**A. T.:** Conceptualization (equal); Data curation (equal); Formal analysis (equal); Investigation (equal); Methodology (equal); Software (lead); Validation (equal); Visualization (lead); Writing – original draft (equal); Writing – review & editing (equal). **S. B.:** Conceptualization (supporting); Data curation (equal); Formal analysis (equal); Investigation (equal); Methodology (supporting); Resources (supporting); Validation (equal); Writing – original draft (equal); Writing – review & editing (equal). **A. K. P.:** Conceptualization (supporting); Data curation (supporting); Formal analysis (supporting); Investigation (supporting); Methodology (supporting); Resources (supporting); Validation (supporting). **K. M.:** Conceptualization (supporting); Formal analysis (supporting); Methodology (supporting); Software (supporting); Writing – review & editing (supporting). **J. R.:** Data curation (supporting); Formal analysis (supporting); Investigation (supporting); Resources (supporting); Validation (supporting). **H. K. F.:** Investigation (supporting). **B. E. C. K.:** Conceptualization (supporting); Funding acquisition (supporting); Methodology (supporting); Project administration (supporting). **H. A. A.:** Funding acquisition (supporting); Project administration (supporting); Resources (supporting); Supervision (supporting). **P. K. J.:** Conceptualization (equal); Funding acquisition (lead); Methodology (equal); Project administration (lead); Resources (lead); Supervision (lead); Writing – review & editing (equal).

## Data Availability

The data that support the findings of this study are available from the corresponding author upon reasonable request.

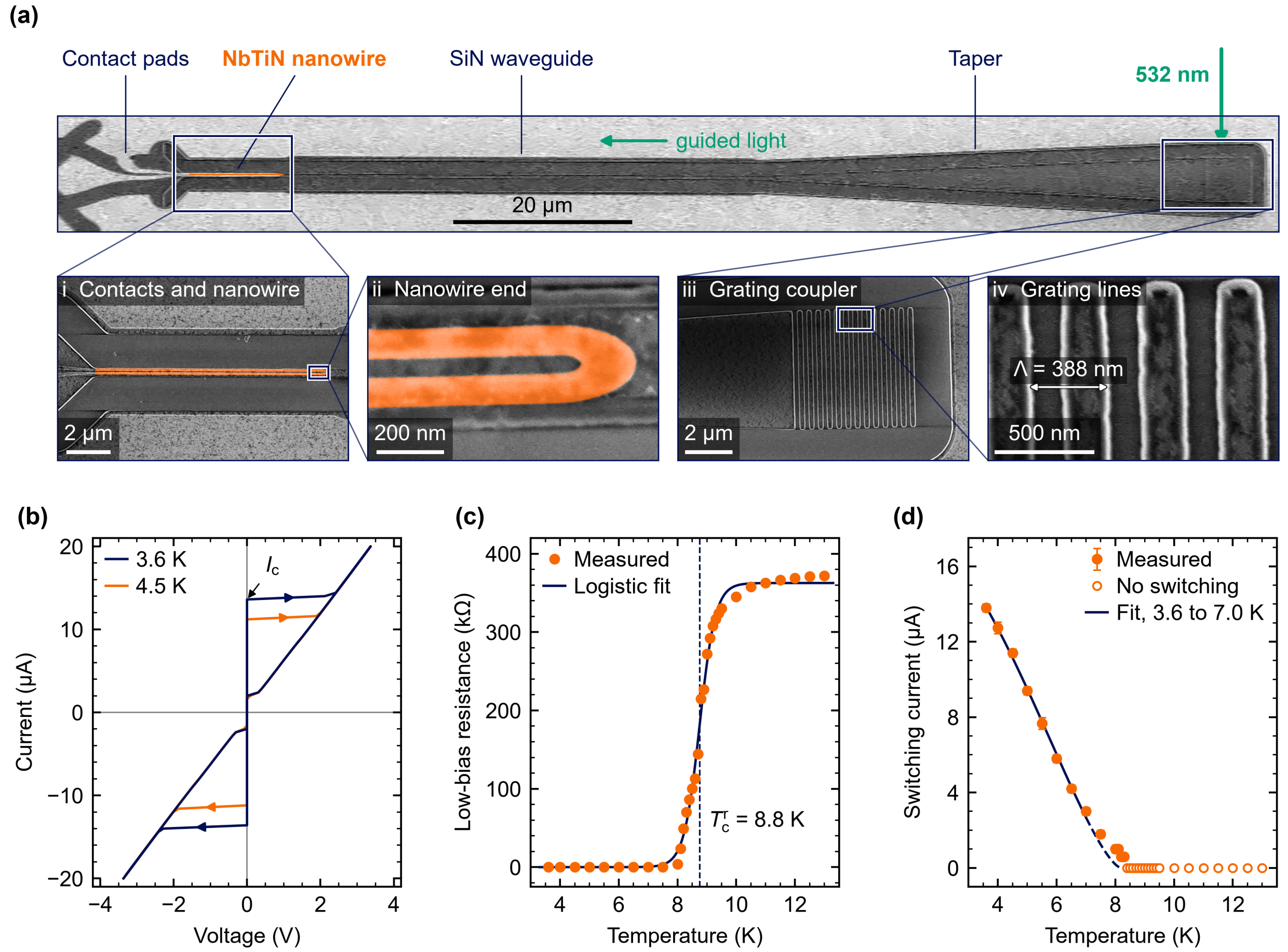

**FIG. 1.** (a) Scanning electron micrographs of the device, with the NbTiN nanowire false-colored orange. Light enters through the grating coupler (right) and is guided along the SiN taper and waveguide to the U-shaped nanowire. Insets: (i) contacts and nanowire, (ii) nanowire end, (iii) grating coupler and (iv) grating lines with the measured period of 388 nm. (b) Current–voltage characteristics at 3.6 and 4.5 K (10 kΩ series resistance subtracted). (c) Low-bias resistance versus temperature with a logistic fit (line); dashed line: $T_c^r$ = 8.8 K. (d) Switching current versus temperature (open symbols: no switching resolved) with a fit of $I_0[1 - (T/T_c^{sw})^2]^{3/2}$ from 3.6 to 7.0 K (dashed: extrapolation).

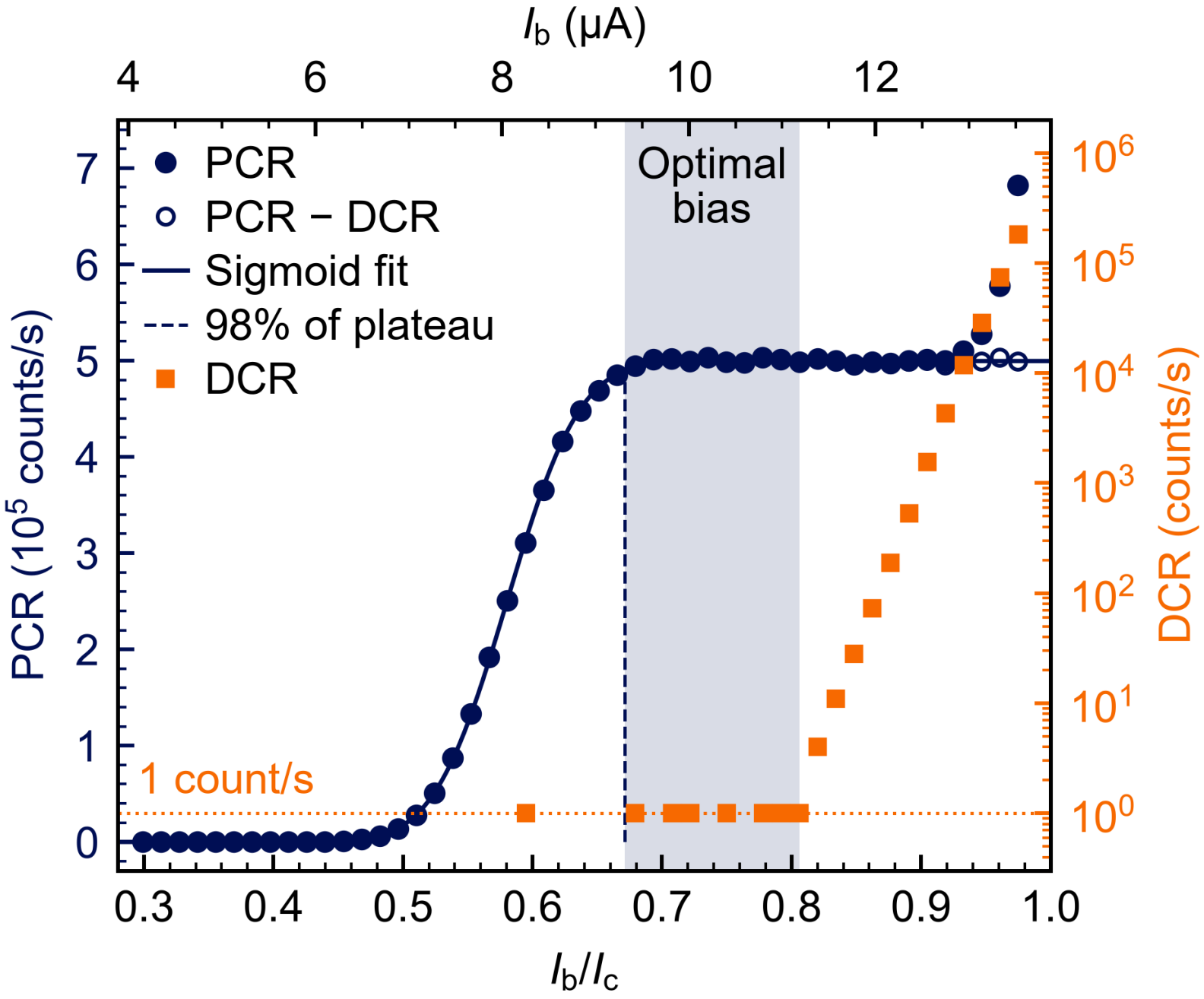

**FIG. 2.** Photon count rate (PCR; left axis) and dark count rate (DCR; right axis) at 3.6 K under 0.78 nW of 532 nm light versus bias current, normalized to $I_c$ = 13.9 μA (bottom axis) and in μA (top axis). Filled circles show the measured PCR and open circles the PCR after subtracting the DCR; the two differ only near $I_c$, where the DCR becomes significant. The DCR was integrated for 1 s per point; points without dark counts are not shown. Solid line: sigmoid fit to PCR − DCR. Dashed line: bias at which the fit reaches 98% of the plateau. Shaded: optimal bias range (PCR on the plateau and DCR ≤ 1 count/s). Dotted line: DCR = 1 count/s.

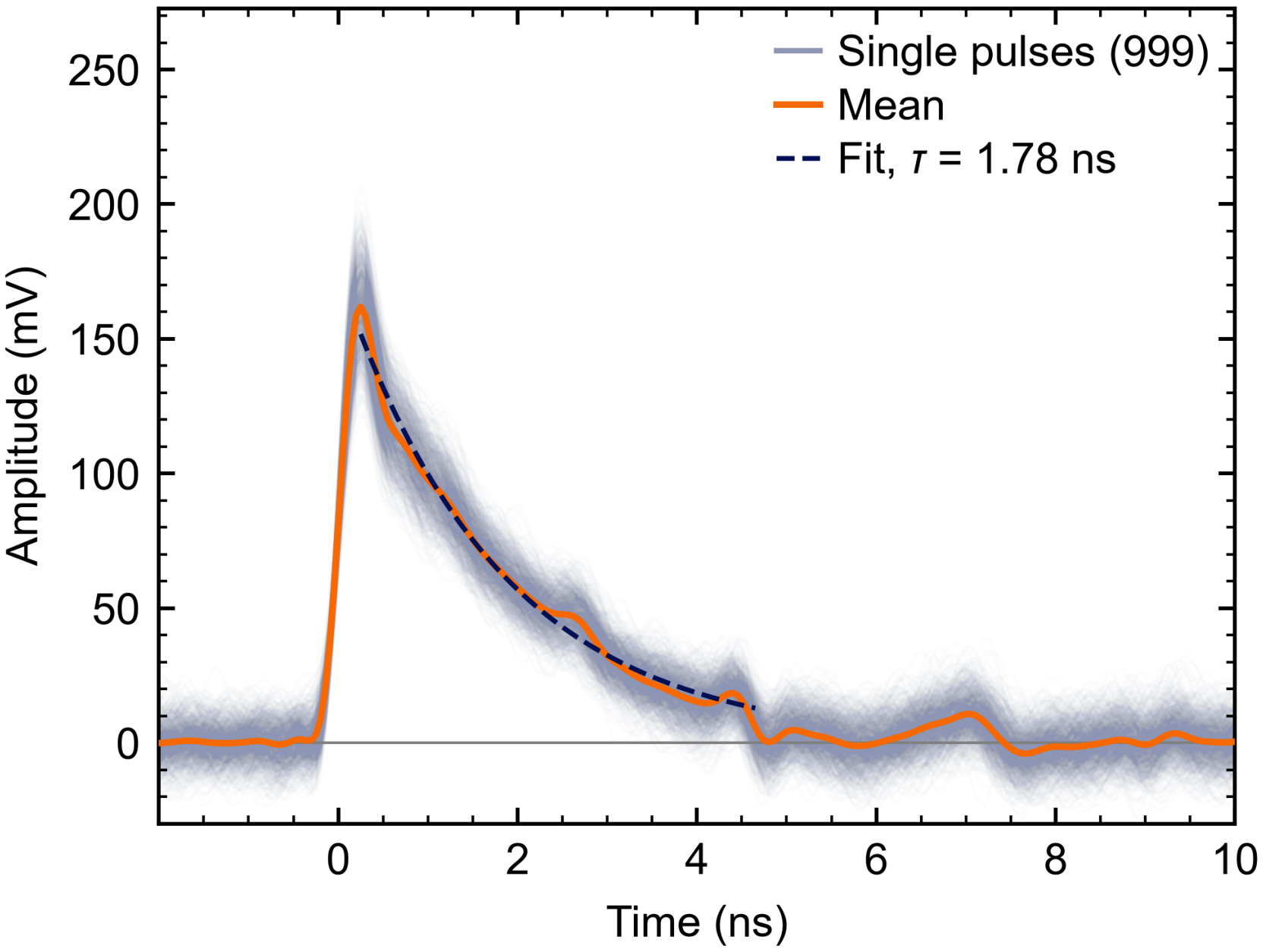

**FIG. 3.** Output pulses at $I_b$ = 11.0 µA and 3.6 K aligned at their 50% rising edge (999 pulses; light lines). Orange: mean pulse. Dashed: single-exponential fit to its falling edge, giving $\tau$ = 1.78 ns.

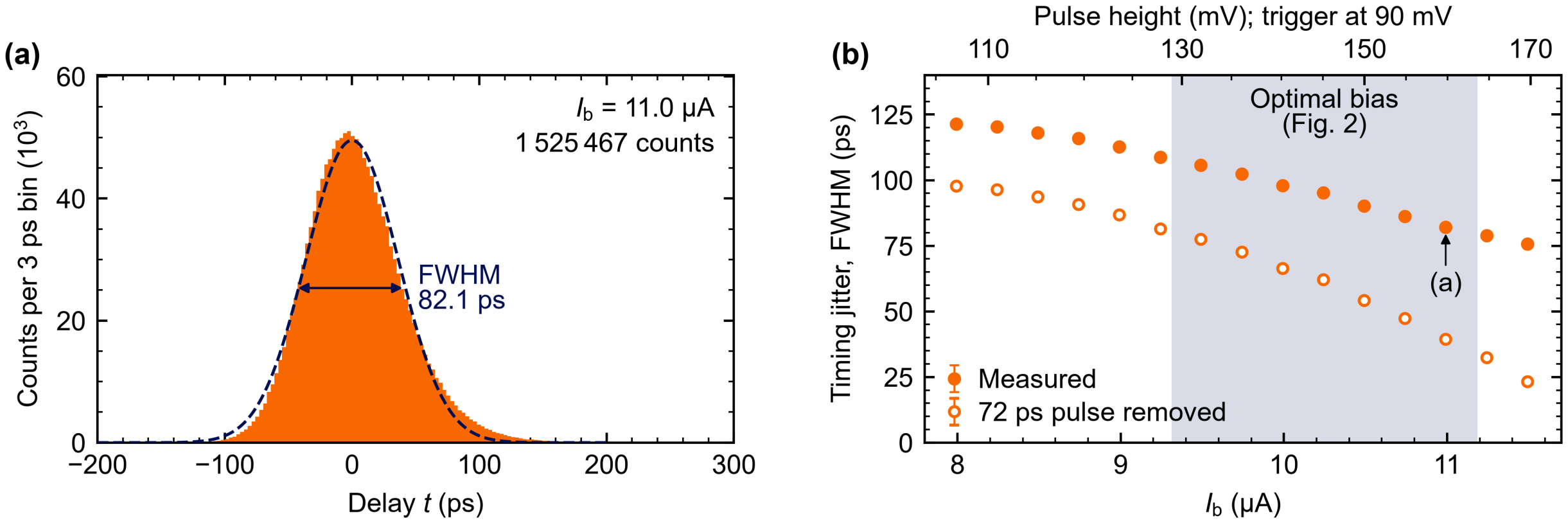

**FIG. 4.** Timing jitter at 3.6 K. (a) Histogram of the delay between the reference photodiode and the SNSPD at $I_b$ = 11.0 µA (3 ps bins). Dashed line: Gaussian fit to the core, whose center defines $t = 0$. Arrow: FWHM of the histogram, (82.1 ± 0.2) ps. (b) FWHM versus bias current as measured (filled) and with the 72 ps laser pulse removed in quadrature (open). Shaded: optimal bias range of Fig. 2. Arrow: bias of (a). Top axis: pulse height. Filled symbols are system values, not corrected for the instrument response. Error bars (Poisson resampling) are smaller than the symbols.